%% file: main.tex
\documentclass[11pt,aps,prd,onecolumn,nofootinbib,amsmath,amssymb,longbibliography,floatfix]{revtex4-2}
\usepackage[T1]{fontenc}
\usepackage{amsmath,amssymb,bm,booktabs,xcolor,pgfplots}
\pgfplotsset{compat=1.18}
\definecolor{inkblue}{HTML}{1668A8}
\definecolor{berry}{HTML}{B0306A}
\definecolor{darkorange}{HTML}{FF8C00} % of Figs. HFS1SSummaryVV, HFS2SSummaryVV in arXiv:2205.10076
\usepackage[colorlinks,linktoc=all,linkcolor=cyan,citecolor=blue,urlcolor=blue]{hyperref}
\hypersetup{pdftitle={Scaling the hyperfine splitting of hydrogen to muonic hydrogen: a ground-state prediction},pdfauthor={Vladimir Pascalutsa}}
\usepackage{report} % layout only; remove for the journal version
\providecommand\shorttitle[1]{}
\providecommand\runin[1]{\par\textit{#1}\ }
\shorttitle{Scaling the hyperfine splitting of $\rH$ to $\muH$}
\input{numbers}
\def\beq{\begin{equation}}
\def\eeq{\end{equation}}
\def\bea{\begin{eqnarray}}
\def\eea{\end{eqnarray}}
\def\nn{\nonumber}
\def\eqlab#1{\label{eq:#1}}
\def\Eqref#1{Eq.~(\ref{eq:#1})}
\def\Figref#1{Fig.~\ref{fig:#1}}
\def\Tabref#1{Table~\ref{tab:#1}}
\def\Secref#1{Sec.~\ref{sec:#1}}
\def\tD{\tilde\Delta}
\def\muH{\mu{\rm H}}
\def\rH{{\rm H}}
\begin{document}
\title{Scaling the hyperfine splitting of hydrogen to muonic hydrogen: a ground-state prediction}
\author{Vladimir Pascalutsa}
\affiliation{Institut f\"ur Kernphysik, Johannes Gutenberg-Universit\"at Mainz, D-55099 Mainz, Germany}
\date{December 28, 2026}

\begin{abstract}
The hunt for the (nearly forbidden) $1S$ hyperfine transition in muonic hydrogen needs an accurate theory prediction. The best ones employ the precise measurement of the same transition in ordinary hydrogen. The proton is the same in the two atoms, and its effect can be taken from hydrogen and multiplied by a ratio of masses. With the parts that do not scale recalculated here, the ground-state hyperfine splitting of muonic hydrogen is predicted to be 182.6224(36)~meV. This is entirely consistent with the recent prediction, 182.626(5)~meV, obtained with a different scaling, but about 1.5$\sigma$ lower than our 2022 prediction, which used the same scaling. The reasons for the difference are explained.
\end{abstract}
\maketitle
\vspace{-3ex} % the title has two lines; keeps page 2 from running over
\tableofcontents

\section{Introduction}
\label{sec:intro}
The ground-state hyperfine splitting of hydrogen (H) is one of the best-measured quantities in physics~\cite{Hellwig1970,Essen:1971inw}. It is known to a millihertz, twelve orders of magnitude below its value, while the theory~\cite{Eides:2000xc} stops at 1~ppm, limited by the structure of the proton~\cite{Zemach:1956zz,Bodwin:1987mj,Volotka:2004zu,Karshenboim:2005iy}. In muonic hydrogen ($\muH$) the effects of the proton structure are two hundred times larger. The CREMA Collaboration at PSI~\cite{Amaro:2021goz}, the FAMU Collaboration at RIKEN-RAL~\cite{FAMU:2025qkv}, and a group at J-PARC~\cite{Kanda:2018oay} are searching for the $1S$ hyperfine transition in $\muH$, with a precision that can reach 1~ppm or better~\cite{Nuber:2022wlq}, because the transition is so narrow. The flip side of the coin is that it will be hard to find, and an accurate theory prediction is needed to set the search range.

The best predictions employ the measurement in H. The proton is the same in the two atoms, so its effect can be taken from H and multiplied by a ratio of masses, and only the parts that do not scale have to be calculated. Between muonium and hydrogen, scaling of this kind has been used many times, see, e.g., Ref.~\cite{Brodsky:2004ck}. From H to $\muH$ it was first proposed by Pineda~\cite{Pineda:2002as}, who noted that in effective field theory the short-distance part of the proton structure is the same in the two atoms, up to corrections of the order of the lepton mass over the proton mass. Dupays \textit{et al.}~\cite{Dupays:2003zz} extracted the Zemach radius from hydrogen with $\muH$ in view.

There are two natural choices for the mass-ratio scaling: lepton masses~\cite{Peset:2016wjq,Maron:2026wrm} and reduced masses~\cite{Tomalak:2018uhr,Antognini:2022xoo}. The latter appears to be more accurate, because two cancellations take place.\footnote{In an exact calculation the choice of the ratio would not matter, because the parts that do not scale change accordingly. The better choice is the one that leaves the smaller uncertainty in these parts.} The largest effect, the Zemach term, cancels exactly, while with the lepton masses a part of it remains and has to be calculated. The radiative corrections inside the loop of the two-photon exchange cancel almost completely as well, if they are made part of the scaling, as was done in our 2022 review~\cite[Sec.~4.3]{Antognini:2022xoo}. What is left is the correction to the wave function, which is known accurately. The effect of the proton structure can therefore be taken from H as measured, without knowing how it is divided between the Zemach term and the polarizability.

The main motivation of this note is to correct the 2022 prediction in view of recent developments, in particular in the recoil corrections~\cite{Maron:2026wrm,Hevler:2026}. The resulting prediction for the $1S$ hyperfine splitting of $\muH$ improves on the 2022 one mainly through the corrections of relative order $(Z\alpha)^2$. The scaling is described in \Secref{scaling}, with an explanation of the two cancellations. The predictions are compared in \Secref{pred}, and the technical parts are in the appendices.

\section{Reduced-mass scaling with radiative corrections}
\label{sec:scaling}
%\subsection{Cancellation of the Zemach term}
%\label{sec:zemach}
The splitting of the $nS$ level is written as\footnote{The conventions are those of Ref.~\cite{Antognini:2022xoo}, with $\hbar=c=1$: $\alpha$ is the fine-structure constant, $Z=1$ the nuclear charge, $m$ and $M$ are the lepton and proton masses, and $\mu_p$ is the magnetic moment of the proton in nuclear magnetons.}
\beq
E_{nS\text{-hfs}}=\frac{E_{\rm F}}{n^3}\left(1+\Delta\right),
\qquad E_{\rm F}=\frac{8(Z\alpha)^4m_r^3}{3mM}\,\mu_p,
\eqlab{EF}
\eeq
where $E_{\rm F}$ is the Fermi energy, $m_r=mM/(m+M)$ is the reduced mass, and $\Delta$ stands for all sorts of corrections, given relative to $E_{\rm F}/n^3$. The leading effect of the proton structure comes from the two-photon exchange. It consists of the Zemach term~\cite{Zemach:1956zz}, the recoil, and the polarizability contribution,
\beq
\Delta_{p}=\Delta_{\rm Z}+\Delta_{\rm recoil}+\Delta_{\rm pol},\qquad
\Delta_{\rm Z}=-\frac{2r_{\rm Z}}{a_B},\qquad a_B=\frac{1}{Z\alpha\,m_r}.
\eqlab{Zemach}
\eeq
The Zemach term, by far the largest of the three, is the ratio of two sizes, that of the proton, given by the Zemach radius $r_{\rm Z}$, and that of the atom, given by the Bohr radius $a_B$. The proton is the same in the two atoms, and the lepton enters only through $a_B$, which is set by the reduced mass.

The polarizability contribution is much smaller, but it is also the least known. The recoil contribution is singled out in what follows, because it has the smallest absolute uncertainty of the three contributions~\cite{Antognini:2022xqf,Hagelstein:2023owe}. It does not scale, since its kernel depends on the lepton mass, and is calculated in each of the atoms, together with the radiative corrections to it.

%\subsection{From hydrogen to muonic hydrogen}
%\label{sec:formula}
The difference between the measured splitting in H and all other contributions, see Appendix~\ref{app:budget}, gives the sum of the Zemach term and the polarizability contribution, including the radiative corrections to them. As in Ref.~\cite[Sec.~4.3]{Antognini:2022xoo}, we write it as
\beq
\Delta_{{\rm Z}+{\rm pol}}(\rH)=b_{1S}(\rH)\,\Delta_{\rm Z}(\rH)+c_{1S}(\rH)\,\Delta_{\rm pol}(\rH),
\eqlab{bc}
\eeq
where $b_{nS}$ and $c_{nS}$ are the radiative-correction factors to be specified below. The corresponding energy is $(E_{\rm F}/n^3)\,\Delta_{{\rm Z}+{\rm pol}}$. To go from H to $\muH$, only the radiative factors are assumed to depend on the masses in a non-trivial way, while $\Delta_{\rm Z}$ and $\Delta_{\rm pol}$ scale linearly, up to a remainder $\tD_{\rm pol}$:
\beq
\frac{\Delta_{\rm Z}(\rH)}{m_r(\rH)}=\frac{\Delta_{\rm Z}(\muH)}{m_r(\muH)},\qquad
\frac{\Delta_{\rm pol}(\rH)}{m_r(\rH)}=\frac{\Delta_{\rm pol}(\muH)-\tD_{\rm pol}}{m_r(\muH)}.
\eqlab{linear}
\eeq
For the Zemach term the linear scaling is exact, whereas for the polarizability contribution it is not. In Ref.~\cite{Antognini:2022xoo} the remainder was neglected, and an uncertainty was assigned to it. Here it is calculated, see \Eqref{Npol}.

The sum in $\muH$ is then expressed via the one in H as follows:
\bea
\Delta_{{\rm Z}+{\rm pol}}(\muH)&\simeq&\frac{m_r(\muH)}{m_r(\rH)}\,\frac{b_{nS}(\muH)}{b_{1S}(\rH)}\,\Delta_{{\rm Z}+{\rm pol}}(\rH)+\tD_{\rm pol}\nn\\
&&-\,\Delta_{\rm pol}(\muH)\left[c_{1S}(\rH)\,\frac{b_{nS}(\muH)}{b_{1S}(\rH)}-c_{nS}(\muH)\right],
\eqlab{scaling}
\eea
where the radiative correction to $\tD_{\rm pol}$ is neglected.
The first line contains the sum as measured in H, multiplied by the ratio of the reduced masses and by that of the radiative factors. The second line contains the polarizability contribution alone. The square brackets show how much the weights $b$ and $c$ change with respect to each other. They vanish if
\beq
\frac{b_{nS}(\muH)}{b_{1S}(\rH)}=\frac{c_{nS}(\muH)}{c_{1S}(\rH)},
\eqlab{condition}
\eeq
i.e., if the two weights change in the same proportion, which is a crucial conjecture. This is what happens, to a very good approximation, as shown in what follows.

The radiative-correction factors in H are
\beq
b_{1S}(\rH)\simeq1+\frac{3\alpha(Z\alpha)}{8}+\frac{4\alpha}{3\pi}\left(\ln\frac{35}{8m_er_{\rm Z}}-\frac{317}{210}\right)-\frac{5\alpha}{4\pi},\qquad c_{1S}(\rH)\simeq1+\frac{3\alpha(Z\alpha)}{8},
\eqlab{bH}
\eeq
and in $\muH$
\bea
b_{nS}(\muH)&\simeq&1+\frac{\alpha}{\pi}\,C_1(nS)+\frac{4\alpha}{3\pi}\left(\ln\frac{35}{8m_er_{\rm Z}}-\frac{317}{210}\right)-\frac{\alpha}{\pi}\left[\frac54+O(m_\mu r_{\rm Z})\right],\nn\\
c_{nS}(\muH)&\simeq&1+\frac{\alpha}{\pi}\,C_1(nS).
\eqlab{bmu}
\eea
The corrections are, respectively, the electron vacuum polarization (eVP) in the wave function, the eVP insertion in the elastic two-photon exchange, and the self-energy and anomalous magnetic moment of the lepton in the Zemach term. The first amounts to $\NwH\times10^{-5}$ in H, and to \Nwone\ and \Nwtwo\ in the $1S$ and $2S$ levels of $\muH$. The function $C_1(nS)$ is given in Appendix~\ref{app:budget}. The other two corrections are written for dipole form factors, cf.\ Ref.~\cite{Karshenboim:1996ew}. The second one is \NVPin\ in both atoms, and the third $-\NSEinH$ in H and $-\NSEinmu$ in $\muH$, see \Eqref{SEmass}. In either atom, $b_{nS}$ and $c_{nS}$ differ by about \NlZH\%. The square brackets are nevertheless more than ten times smaller. To first order in the corrections, the square brackets for the $1S$ level are
\bea
c_{1S}(\rH)\,\frac{b_{1S}(\muH)}{b_{1S}(\rH)}-c_{1S}(\muH)&\simeq&
\underbrace{\Nwone-\Nwone}_{\text{wave function}}\;+\;\underbrace{\NVPin-\NVPin}_{\text{eVP in the loop}}\;+\;\underbrace{\NSEinH-\NSEinmu}_{\text{self-energy}}\nn\\
&\simeq&\Nbracket\times10^{-4},
\eqlab{bracket}
\eea
and they add up to the same for the $2S$ level.\footnote{In Ref.~\cite[Eq.~45]{Antognini:2022xoo} only the leading term of the self-energy was included. It is the same in the two atoms, and the square brackets there were therefore more than ten times smaller.}

With the square brackets in \Eqref{scaling} this small, the polarizability contribution does not have to be known well. This is fortunate, because it is difficult to calculate. In chiral perturbation theory it is a small difference of large terms~\cite{Hagelstein:2018bdi,Hagelstein:2023owe}, with an uncertainty much larger than that of the prediction. But even a contribution of \Npolbig~ppm in $\muH$ would give only \Nbrbig~ppm in the second line of \Eqref{scaling}. The second line is therefore negligible, and the first one takes the measured sum over to $\muH$ as it is, no matter how it is divided between the Zemach term and the polarizability contribution. Only the remainder $\tD_{\rm pol}$ has to be calculated, and it is known much better, see \Eqref{Npol}.

The radiative corrections in the first line cancel as well. Those to the Zemach term inside the loop are about \NloopZmueV~$\mu$eV in $\muH$, several times the uncertainty of the predictions below, but the splitting measured in H already contains them, and they are carried over with it. What is left is the ratio $b_{1S}(\muH)/b_{1S}(\rH)\simeq\Nbratio$. It comes mainly from the correction to the wave function, which is known accurately, and shifts the $1S$ splitting by \Nbshift~ppm.

This is the advantage over a more na\"{\i}ve reduced-mass scaling~\cite{Tomalak:2018uhr}, which contains only the ratio of the reduced masses, $m_r(\muH)/m_r(\rH)$, without the factor $b_{nS}(\muH)/b_{1S}(\rH)$. There the radiative corrections to the two-photon exchange are first subtracted in H, and then added in $\muH$. For the terms that are not known, an uncertainty of relative order $\alpha$ is assigned to the two-photon exchange in each atom, which makes up most of the uncertainty of \NTomunc~$\mu$eV in Ref.~\cite{Tomalak:2018uhr}. In \Eqref{scaling} most of it is not needed, because the corrections to the Zemach term that depend only on the virtuality cancel, whether they are known or not.

\section{Predictions}
\label{sec:pred}
\subsection{Based on reduced masses}
\label{sec:reduced}
\begin{figure}[thb]
\centering
\pgfplotsset{hfsfig/.style={scale only axis,width=0.35\textwidth,height=0.25\textwidth,ymin=0.4,ymax=6.5,tick label style={font=\small},label style={font=\small},ytick={5,4,3,2,1},ytick style={draw=none},scaled x ticks=false,x tick label style={/pgf/number format/fixed,/pgf/number format/fixed zerofill},clip=false,axis on top},
 naive/.style={only marks,mark=diamond*,mark size=3.1pt,berry,x filter/.expression={\thisrow{group}==2?x:nan},error bars/.cd,x dir=both,x explicit,error bar style={berry,line width=1.1pt},error mark options={berry,rotate=90,mark size=2.8pt,line width=1.1pt}},
 reduced/.style={only marks,mark=*,mark size=2.4pt,darkorange,x filter/.expression={\thisrow{group}==1?x:nan},error bars/.cd,x dir=both,x explicit,error bar style={darkorange,line width=1.1pt},error mark options={darkorange,rotate=90,mark size=2.8pt,line width=1.1pt}},
 lepton/.style={only marks,mark=square*,mark size=2.1pt,inkblue,x filter/.expression={\thisrow{group}==0?x:nan},error bars/.cd,x dir=both,x explicit,error bar style={inkblue,line width=1.1pt},error mark options={inkblue,rotate=90,mark size=2.8pt,line width=1.1pt}}}
{\small\pgfplotslegendfromname{hfsleg}}\par\medskip
\begin{tikzpicture}[baseline=(current axis.south)]
\begin{axis}[hfsfig,xlabel={$1S$ splitting (meV)},xmin=182.5402,xmax=182.6682,xtick={182.56,182.60,182.64},x tick label style={/pgf/number format/precision=2},yticklabels={this work,Maro\'n \textit{et al.}\ 2026,Antognini \textit{et al.}\ 2022,Tomalak 2019,Peset and Pineda 2017},legend to name=hfsleg,legend columns=3,legend style={draw=none,/tikz/every odd column/.append style={column sep=.4em},/tikz/every even column/.append style={column sep=2em}}]
\addplot[draw=none,fill=black!6,forget plot] coordinates {(\NbandAlo,0.4)(\NbandAhi,0.4)(\NbandAhi,6.5)(\NbandAlo,6.5)} \closedcycle;
\addplot[black!65,dashed,thick,forget plot] coordinates {(\NbandAlo,0.4)(\NbandAlo,6.5)};
\addplot[black!65,dashed,thick,forget plot] coordinates {(\NbandAhi,0.4)(\NbandAhi,6.5)};
\addplot[reduced] table[x=E,y=y,x error=err]{figs/scaled_1S.dat};
\addlegendentry{reduced-mass}
\addplot[naive] table[x=E,y=y,x error=err]{figs/scaled_1S.dat};
\addlegendentry{na\"{\i}ve reduced-mass}
\addplot[lepton] table[x=E,y=y,x error=err]{figs/scaled_1S.dat};
\addlegendentry{lepton-mass}
\node[font=\scriptsize,anchor=center] at (axis cs:182.5954,5.95) {from $2S$ measurement};
\end{axis}
\end{tikzpicture}\hfill
\begin{tikzpicture}[baseline=(current axis.south)]
\begin{axis}[hfsfig,xlabel={$2S$ splitting (meV)},xmin=22.802,xmax=22.818,xtick={22.805,22.810,22.815},x tick label style={/pgf/number format/precision=3},yticklabels={}]
\addplot[draw=none,fill=black!15] coordinates {(\NbandBlo,0.4)(\NbandBhi,0.4)(\NbandBhi,6.5)(\NbandBlo,6.5)} \closedcycle;
\addplot[reduced] table[x=E,y=y,x error=err]{figs/scaled_2S.dat};
\addplot[naive] table[x=E,y=y,x error=err]{figs/scaled_2S.dat};
\addplot[lepton] table[x=E,y=y,x error=err]{figs/scaled_2S.dat};
\node[font=\scriptsize,anchor=center] at (axis cs:22.8089,5.95) {CREMA measurement};
\end{axis}
\end{tikzpicture}
\caption{The predictions of \Tabref{compare} for the hyperfine splittings of $\muH$, from newer to older. ``Na\"{\i}ve'' means without the factor $b_{nS}(\muH)/b_{1S}(\rH)$, see \Secref{scaling}. Left panel: the $1S$ splitting. It has not been measured yet, and the dashed band is the measured $2S$ splitting, carried over by \Eqref{D21num}. Right panel: the $2S$ splitting. The band is the measurement of Ref.~\cite{Antognini:2013txn}. The two axes are related by \Eqref{D21num} as well, so that the panels can be compared directly.}
\label{fig:scaled}
\end{figure}
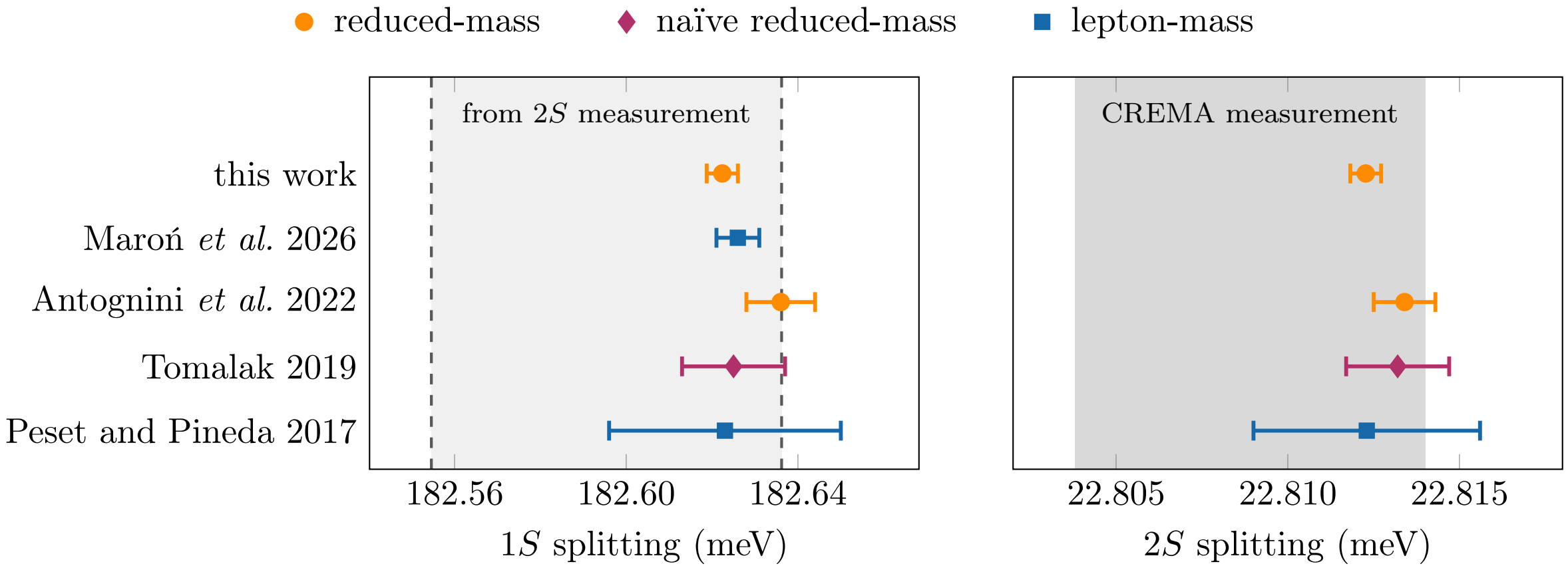

With \Eqref{scaling} and the contributions listed in Appendix~\ref{app:budget} one obtains
\beq
E_{1S\text{-hfs}}(\muH)=\NEoneS~{\rm meV},\qquad
E_{2S\text{-hfs}}(\muH)=\NEtwoS~{\rm meV}.
\eqlab{prediction}
\eeq
In frequency units the $1S$ splitting is \NEoneSGHz~GHz. The uncertainty of \NUppm~ppm comes mainly from the parts of the two-photon exchange that do not follow from hydrogen. These are the remainder $\tD_{\rm pol}$, calculated in chiral perturbation theory, and the recoil, which depends on the form factors of the proton. The largest part of the uncertainty is due to the Zemach radius, for which the form factors and the splitting of H give different values, see Appendix~\ref{app:budget}. The estimate does not cover all combinations of the models. \Tabref{compare} and \Figref{scaled} show this result together with the other predictions obtained by scaling. The largest difference, that from Ref.~\cite{Antognini:2022xoo}, is explained below.

\begin{table}[thb]
\caption{Hyperfine splittings of $\muH$ (meV) scaled from the measured splitting of hydrogen.}
\label{tab:compare}
\begin{tabular*}{\textwidth}{@{\extracolsep{\fill}}lcc@{}}
\toprule
 & $1S$ & $2S$\\
\midrule
\input{table_scaled}\unskip\\
\bottomrule
\end{tabular*}
\end{table}

The 2022 prediction~\cite{Antognini:2022xoo} is based on the same scaling, including the cancellation of the radiative corrections, but its $1S$ splitting is higher by \Nrevdiff~$\mu$eV. With the input of that work, its result is reproduced here. The difference comes mainly from two corrections of relative order $(Z\alpha)^2$. The finite size of the proton was included there at this order in the $2S$ level, but not in the $1S$, and the recoil was included to first order in $m/M$. Here the two are calculated together for the actual masses, see Appendix~\ref{app:orders}. This lowers the splitting by \Ncthree~$\mu$eV. Most of the uncertainty in Ref.~\cite{Antognini:2022xoo} was assigned to such higher-order corrections, and the present uncertainty is therefore less than half as large.

\subsection{Based on lepton masses}
\label{sec:lepton}
The muon is not light in comparison with the proton, and so the ratio of the lepton masses is larger than that of the reduced masses,
\beq
\frac{m_\mu}{m_e}\simeq\Nmassovers\,\frac{m_r(\muH)}{m_r(\rH)} .
\eqlab{ratio}
\eeq
With the lepton masses, \Nmasspercent\% of the Zemach term is therefore left, or \NZleftmueV~$\mu$eV in $\muH$. This part has to be calculated from the form factors of the proton, together with the radiative corrections to it. With the reduced masses it is absent, and only the recoil depends on the form factors. With the uncertainties estimated in Appendix~\ref{app:budget}, the two-photon exchange in $\muH$ is known to \NutwoR~ppm with the reduced masses, and to \NutwoL~ppm with the lepton masses.

In the prediction of Maro\'n \textit{et al.}~\cite{Maron:2026wrm} the whole two-photon exchange, including the recoil, is multiplied by $m_\mu/m_e$. The Zemach term is defined there with $m$ in place of $m_r$, so that it cancels as well, and the \Nmasspercent\% by which the two definitions differ is moved to the recoil. Most of the radiative corrections to the two-photon exchange calculated in Ref.~\cite{Maron:2026wrm} cancel in our approach. In the square brackets of \Eqref{scaling} they cancel almost completely, and only the remainder $\tD_{\rm pol}$ of the polarizability contribution has to be calculated.

Peset and Pineda~\cite{Peset:2016wjq} use the lepton masses as well, which in their case follows from effective field theory. At distances much shorter than the Compton wavelength of the lepton, the two-photon exchange is a contact interaction, which, relative to the Fermi energy, is proportional to $m$~\cite{Pineda:2002as}. They calculate the remainder in heavy-baryon chiral perturbation theory, with a larger uncertainty.

\subsection{Without scaling}
\label{sec:without}
Predictions without scaling are less accurate. Their uncertainty is almost five times larger than the one in \Eqref{prediction} if only the Zemach radius is taken from hydrogen~\cite{Hagelstein:2023owe}, and from about three~\cite{Maron:2026wrm} to eleven~\cite{Carlson:2011af} times larger if hydrogen is not used at all, the latter for the $2S$ level.

\subsection{Based on the \texorpdfstring{$2S$}{2S} measurement}
\label{sec:exp}
The $2S$ splitting has been measured by the CREMA Collaboration~\cite{Antognini:2013txn}. It is related to the $1S$ splitting by theory with almost no input on the two-photon exchange, because the leading contact interactions cancel in the combination
\beq
8E_{2S\text{-hfs}}(\muH)-E_{1S\text{-hfs}}(\muH)=\NDtwoone~\mu{\rm eV},
\eqlab{D21num}
\eeq
see Appendix~\ref{app:orders}. The measured $2S$ splitting can therefore be carried over to the $1S$ level, as shown by the dashed band in the left panel of \Figref{scaled}. It is consistent with all the predictions, and an order of magnitude less precise than the best of them.

Once the $1S$ transition is discovered, \Eqref{D21num} can be used in the opposite direction. The uncertainty is then divided by eight, and a measurement to 1~ppm gives the $2S$ splitting to \NuTinv~$\mu$eV, about \NgTinv\ times more precisely than it has been measured. The Lamb shift of $\muH$ is hardly improved by this, because it was obtained from a combination of two $2S$--$2P_{3/2}$ transitions in which the $2S$ splitting cancels~\cite{Antognini:2013txn}. The difference of the two transitions, on the other hand, contains the hyperfine splittings of $2S$ and $2P_{3/2}$, and the latter has so far been taken from theory~\cite{Antognini:2013rsa}. The measured $2S$ splitting relies on the calculated splitting of $2P_{3/2}$, because only the difference of the two, \NSPdiff~meV, is observed. With a precise $2S$ splitting, that of $2P_{3/2}$ can be extracted.

\subsection{Scaling from other measurements}
\label{sec:other}
\textit{Muonium} has no proton, and its splitting tests the point-particle part of the theory used for hydrogen. Theory and experiment agree~\cite{Eides:2018rph,Eides:2025veo}, at a level limited by the knowledge of the ratio of the muon and electron masses. The MuSEUM experiment at J-PARC~\cite{MuSEUM:2025cmo} and the Mu-MASS experiment at PSI~\cite{Crivelli:2018vfe} will improve on this. The prediction for $\muH$ would gain little, however, because the theory of H contributes only \NuH~ppm to its uncertainty of \NUppm~ppm.

\textit{The $1S$--$2S$ transition} in hydrogen~\cite{Parthey:2011lfa}, the most precisely measured of all, cannot constrain the Lamb shift of $\muH$ in the same way. Together with other transitions it determines the charge radius of the proton. The elastic two-photon exchange, however, grows with one more power of $m_r$ at leading order, and is negligible in H. Hydrogen carries no information on it.

\section{Conclusions}
\label{sec:concl}
A more accurate prediction, \Eqref{prediction}, has been obtained for the $1S$ hyperfine splitting of muonic hydrogen, mainly by combining the optimal scaling
of Ref.~\cite{Antognini:2022xoo} with a better calculation of the parts that do not scale, in particular of the finite-size and recoil corrections of relative order $(Z\alpha)^2$.

The remaining uncertainty comes mainly from the proton structure in the parts that do not scale. The forthcoming measurement of the $1S$ splitting at the ppm level will therefore give a very stringent constraint on the spin structure of the proton. It may also improve the determination of the $2S$ splitting through \Eqref{D21num}. The transitions measured by CREMA between the $2S$ and $2P$ levels will then provide a consistency check for the hyperfine splitting of $2P_{3/2}$, which has so far been taken from theory.

\acknowledgments
This work is supported by the Deutsche Forschungsgemeinschaft (DFG) through the Collaborative Research Center 1660 ``Hadrons and Nuclei as Discovery Tools'' (grant 514321794).

\section*{Data availability}
The scripts and numerical results are available at \href{https://github.com/HiWARPs/muH-theory}{github.com/HiWARPs/muH-theory}.

\section*{Statement on the use of AI}
AI tools (Opus 5.6, Anthropic; Astra 6.3, OpenAI) were used in the calculations, the checks, and the drafting of this work.

\appendix
\section{Contributions to the splittings}
\label{app:budget}
\Tabref{budget} lists the contributions to $\Delta$ of \Eqref{EF} in H and $\muH$. The recoil in the two-photon exchange is taken from the dispersive analysis of Ref.~\cite{Antognini:2022xqf}, the hadronic vacuum polarization from Ref.~\cite{Hagelstein:2026mek}, the weak interaction from Ref.~\cite{Maron:2026wrm}, and the higher-order radiative terms from Refs.~\cite{Karshenboim:2005iy,Maron:2026wrm}. The remaining entries have been recalculated with the constants of Ref.~\cite{Mohr:2024kco}. In particular, the radiative corrections to the two-photon exchange are evaluated with the proton form factors and with the recoil included, and eVP in the one-photon exchange is treated to all orders in the one- and two-loop potentials.

\begin{table}[htb]
\caption{Contributions to the hyperfine splitting, \Eqref{EF}, in ppm of $E_{\rm F}/n^3$. The Zemach term and the polarizability are obtained in H as the difference between experiment and the sum above, and in $\muH$ by scaling, \Eqref{scaling}. Sums may differ in the last digit because of rounding.}
\label{tab:budget}
\begin{tabular*}{\textwidth}{@{\extracolsep{\fill}}lrrr@{}}
\toprule
 & H, $1S$ & $\muH$, $1S$ & $\muH$, $2S$\\
\midrule
\input{table_budget}\unskip\\
\bottomrule
\end{tabular*}
\end{table}

\runin{Hydrogen.}
The difference between the measured splitting and the sum of the calculated terms is
\beq
\Delta_{{\rm Z}+{\rm pol}}(\rH)=\NXH~{\rm ppm}.
\eqlab{XH}
\eeq
This is the value of Ref.~\cite{Antognini:2022xoo}, because the changes in the individual contributions cancel. The error is smaller. In Ref.~\cite{Antognini:2022xoo} it was dominated by the recoil in the two-photon exchange, whose uncertainty is correlated between the two atoms, and is included here in the elastic part below. What remains accounts for the terms missing in the theory of H, the largest of which are the radiative recoil corrections of order $\alpha(Z\alpha)^2m/M$. In $\muH$ it corresponds to \NuH~ppm.

\runin{Radiative factors.}
The function $C_1(nS)$ in \Eqref{bmu}, defined as in Ref.~\cite{Antognini:2022xoo}, gives the first-order correction to the square of the wave function at the origin due to eVP:
\bea
C_1(nS)&=&\int_0^1\!dv\,\frac{v^2(1-v^2/3)}{1-v^2}\,w_{nS}\!\left(\frac{n\,m_ea_B}{\sqrt{1-v^2}}\right),\nn\\
w_{1S}(x)&=&\frac{2}{1+x}+\frac{3+2\ln(1+x)}{(1+x)^2}-\frac{2}{(1+x)^3},\nn\\
w_{2S}(x)&=&\frac{4}{1+x}-\frac{4-8\ln(1+x)}{(1+x)^2}-\frac{8+16\ln(1+x)}{(1+x)^3}\nn\\
&&+\,\frac{23+12\ln(1+x)}{(1+x)^4}-\frac{12}{(1+x)^5}.
\eqlab{C1}
\eea
In $\muH$ it gives $C_1(1S)=\NCwone$ and $C_1(2S)=\NCwtwo$. In H, where $m_ea_B\gg1$, it reduces to the first correction in \Eqref{bH}. The self-energy in the Zemach term is, to second order in the lepton mass and for dipole form factors,
\beq
-\frac{\alpha}{\pi}\left[\frac54-\frac{128\pi}{1225}\left(\frac{57}{4}-16\ln2\right)mr_{\rm Z}+\frac{64}{1225}\left(\frac{11}{2}\ln\frac{35}{8mr_{\rm Z}}-\frac{524}{315}\right)(mr_{\rm Z})^2\right].
\eqlab{SEmass}
\eeq
For the muon it agrees to \NSEser\% with the full integral, which is based on the lepton line of Ref.~\cite{Maron:2026wrm}. The prediction is obtained with the full integral, and with the second order in $\alpha$ included in the correction to the wave function.
% calc: checks/check_radiative_factors.py

\runin{Elastic part.}
The Zemach term and the recoil depend on the form factors of the proton. With the reduced masses the Zemach term cancels, and the part of the recoil that does not scale depends almost only on the Zemach radius $r_{\rm Z}$. For the form factors of Ref.~\cite{Antognini:2022xqf}, with $r_{\rm Z}=\NrZL$~fm, it is $\Nelleft$~ppm in $\muH$, and it increases by \Nelslope~ppm when the radius decreases by 0.001~fm. The parametrizations of Refs.~\cite{Bradford:2006yz,Arrington:2007ux} and a dipole, rescaled to the same radius, agree with this within \Nelshape~ppm.

The splitting of H, on the other hand, requires a smaller radius, $r_{\rm Z}\simeq\NrZtied$~fm, if the polarizability contribution is taken from chiral perturbation theory~\cite{Hagelstein:2023owe}. The effect of this difference of \NdrZ~fm is taken as the uncertainty. It amounts to \NurZtwo~ppm, and to \NurZ~ppm together with the corrections of relative order $(Z\alpha)^2$, which depend on the radius in the same direction. With the lepton masses, where a part of the Zemach term is left, the two-photon exchange alone gives \NurZtwoL~ppm.

\runin{Non-scaling polarizability contribution.}
The part that does not scale, $\tD_{\rm pol}$ in \Eqref{scaling}, is calculated with the pion--nucleon loops of chiral perturbation theory~\cite{Hagelstein:2023owe}:
\beq
\tD_{\rm pol}=\NNpol~{\rm ppm}.
\eqlab{Npol}
\eeq

\runin{Pion exchange.}
The exchange of a neutral pion, which couples to the lepton through two photons, vanishes in the forward direction, and is therefore contained neither in the Zemach term nor in the polarizability contribution~\cite{Hagelstein:2015lph,Hagelstein:2015egb,Huong:2015naj,Dorokhov:2017gst}. In $\muH$ it gives\footnote{The formula in Ref.~\cite{Hagelstein:2015egb} gives the opposite sign, and the one in Ref.~\cite{Huong:2015naj} the same sign as here. The sign is fixed by the backward spin polarizability of the proton, which is dominated by the pion pole and determines the exchange at large distances.} \Npiex~ppm. In H it is negligible, because the coupling is proportional to the mass of the lepton. The coupling to the lepton is obtained from the amplitude of the decay $\pi^0\to e^+e^-$~\cite{Hoferichter:2021lct}. The uncertainty comes from the form factors and from the recoil of the proton.
% the same short-distance term for the two leptons; diagrams with a third photon are negligible

\runin{Axial-vector mesons.}
In contrast to the pion exchange, the exchange of axial-vector mesons~\cite{Dorokhov:2017nzk,Miranda:2021lhb} does not vanish in the forward direction. It is a part of the polarizability contribution, as long as the corresponding dispersion relation needs no subtraction, and to add it would be double counting. It is, however, not contained in the pion--nucleon loops. Its part that does not scale, as estimated in a model, is comparable to the uncertainty in \Eqref{Npol}.

\runin{Inelastic three-photon exchange.}
This contribution has been estimated as \Nthreeph~ppm based on chiral perturbation theory.

\begin{table}[t]
\caption{Changes in the predicted splittings of $\muH$ with respect to Ref.~\cite{Antognini:2022xoo}, in $\mu$eV. The contributions in the upper part were missing there, or included only in part. Sums may differ in the last digit because of rounding.}
\label{tab:changes}
\begin{tabular*}{\textwidth}{@{\extracolsep{\fill}}lrr@{}}
\toprule
 & $1S$ & $2S$\\
\midrule
\input{table_changes}\unskip\\
\bottomrule
\end{tabular*}
\end{table}

\runin{Changes since 2022.}
\Tabref{changes} shows how the splittings of $\muH$ are affected by what has been updated or added since Ref.~\cite{Antognini:2022xoo}. The contributions included there are itemized in Ref.~\cite{Hagelstein:2023owe}. A correction can enter in two ways, directly in $\muH$, and through the theory of H, which changes the value extracted from the measured splitting. The table gives the sum.

The largest update is in the recoil and the finite size at relative order $(Z\alpha)^2$. It comes from the corrections to the limit of a heavy proton in $\muH$, and from the finite size in the $1S$ level, see Appendix~\ref{app:orders}. In the limit of a heavy proton the recoil has recently been corrected~\cite{Hevler:2026}, which gives \NrecHn~ppm in H in place of the \NBYH~ppm of Bodwin and Yennie~\cite{Bodwin:1987mj}. 

\section{Corrections of relative order \texorpdfstring{$(Z\alpha)^2$}{(Z alpha)\texttwosuperior}}
\label{app:orders}
\runin{Difference of the levels.}
Contact interactions, and with them the bulk of the proton structure, cancel in the combination $8E_{2S\text{-hfs}}-E_{1S\text{-hfs}}=E_{\rm F}(\Delta_{2S}-\Delta_{1S})$. What is left at relative order $(Z\alpha)^2$ comes from distances of the order of the Bohr radius, and is calculated here for arbitrary masses. For a Dirac lepton and a proton with an anomalous magnetic moment, the Breit Hamiltonian in second order and the effective operators of the next order~\cite{Zatorski:2022sze} in first order give, with $y=m/(m+M)$,
\bea
\frac{\Delta_{2S}-\Delta_{1S}}{(Z\alpha)^2}&=&\frac58
+y\left[\frac{1}{\mu_p}\left(\frac74\ln2-\frac{73}{64}\right)-\frac{3}{32}-\frac32\ln2+\mu_p\left(\frac74\ln2-\frac{145}{64}\right)\right]\nn\\
&&+\,y^2\left[\frac{1}{\mu_p}\left(\frac{7}{64}-\frac14\ln2\right)-\frac{15}{8}+2\ln2+\mu_p\left(\frac{337}{64}-\frac{15}{4}\ln2\right)\right].
\eqlab{D21}
\eea
The first term is the Breit correction for a heavy proton. The expression agrees with the known result for $\mu_p=1$~\cite{Pachucki:1997zza}, and to first order in $m/M$ with that of Ref.~\cite{Hevler:2026}, where the one used before~\cite{Karshenboim:2001ia} has been corrected. The terms of second order in $y$ are new for $\mu_p\neq1$. They are confirmed by a numerical solution of the Dirac equation in the limit $y\to1$, where the proton becomes a Dirac--Pauli particle in the external field of a heavy lepton.
% relative to E_F the operators are proportional to m_r^2/m^2 = (1-y)^2, m_r^2/(mM) = y(1-y), m_r^2/M^2 = y^2, or, for the kinetic energy, m_r^3(1/m^3 + 1/M^3) = 1 - 3y + 3y^2
 The finite size (f.s.) of the proton adds
\beq
\left.\Delta_{2S}-\Delta_{1S}\right|_{\rm f.s.}=(Z\alpha m_r)^2\left[\frac43\left(\frac32-\ln2\right)r_1^2-\frac{r_M^2}{4}\right],
\qquad r_1^2=r_E^2-\frac{3(\mu_p-1)}{2M^2},
\eqlab{D21fs}
\eeq
where $r_E$ and $r_M$ are the charge and magnetic radii, and $r_1$ is the radius of the Dirac form factor. With eVP and the radiative corrections added, this gives \Eqref{D21num}, in agreement with the $-124(3)$~$\mu$eV of Ref.~\cite{Peset:2016wjq}.

The $1S$ level itself is calculated numerically, from the elastic three-photon exchange with the form factors of the proton and the actual masses. Beyond the Breit correction, this gives \Nrecthree~ppm.

\bibliography{refs}
\end{document}

%% file: numbers.tex
\newcommand{\NEoneS}{\ensuremath{182.6224(36)}}
\newcommand{\NEtwoS}{\ensuremath{22.8123(5)}}
\newcommand{\NEoneSGHz}{\ensuremath{44157.9(9)}}
\newcommand{\NUppm}{\ensuremath{20}}

\newcommand{\NDtwoone}{\ensuremath{{-}124.2(1)}}

\newcommand{\NXH}{\ensuremath{{-}38.694(20)}}

\newcommand{\NNpol}{\ensuremath{15(8)}}

\newcommand{\NrZtied}{\ensuremath{1.01}}
\newcommand{\Nelleft}{\ensuremath{{-}142}}
\newcommand{\Nelslope}{\ensuremath{0.32}}
\newcommand{\Nelshape}{\ensuremath{3}}
\newcommand{\NdrZ}{\ensuremath{0.04}}
\newcommand{\NurZtwo}{\ensuremath{14}}
\newcommand{\NurZtwoL}{\ensuremath{19}}

\newcommand{\Nrecthree}{\ensuremath{43(2)}}

\newcommand{\NurZ}{\ensuremath{17}}

\newcommand{\NuH}{\ensuremath{4}}

\newcommand{\Npiex}{\ensuremath{{-}5(1)}}

\newcommand{\NBYH}{\ensuremath{0.464}}
\newcommand{\NrecHn}{\ensuremath{0.575}}

\newcommand{\Ncthree}{\ensuremath{13}}

\newcommand{\NOrev}{\ensuremath{182.636(8)}}
\newcommand{\NTrev}{\ensuremath{22.8134(9)}}
\newcommand{\NOPP}{\ensuremath{182.623(27)}}
\newcommand{\NTPP}{\ensuremath{22.8123(33)}}
\newcommand{\NOMar}{\ensuremath{182.626(5)}}
\newcommand{\NOTom}{\ensuremath{182.625(12)}}
\newcommand{\NTTom}{\ensuremath{22.8132(15)}}

\newcommand{\NrZL}{\ensuremath{1.054(3)}}

\newcommand{\Nrevdiff}{\ensuremath{14}}

\newcommand{\NZleftmueV}{\ensuremath{151}}

\newcommand{\Nmassovers}{\ensuremath{1.112}}
\newcommand{\Nmasspercent}{\ensuremath{11}}

\newcommand{\NutwoR}{\ensuremath{16}}
\newcommand{\NutwoL}{\ensuremath{23}}

\newcommand{\Nwone}{\ensuremath{0.0041}}
\newcommand{\Nbracket}{\ensuremath{9}}

\newcommand{\NCwone}{\ensuremath{1.731}}
\newcommand{\NCwtwo}{\ensuremath{1.404}}
\newcommand{\NSEser}{\ensuremath{3}}

\newcommand{\Nbratio}{\ensuremath{1.0049}}

\newcommand{\Nbshift}{\ensuremath{{-}35}}

\newcommand{\NloopZmueV}{\ensuremath{20}}

\newcommand{\NTomunc}{\ensuremath{12}}

\newcommand{\Nthreeph}{\ensuremath{2.9(3.6)}}
\newcommand{\NlZH}{\ensuremath{1.5}}

\newcommand{\NwH}{\ensuremath{2}}
\newcommand{\Nwtwo}{\ensuremath{0.0033}}
\newcommand{\NVPin}{\ensuremath{0.0182}}
\newcommand{\NSEinH}{\ensuremath{0.0029}}
\newcommand{\NSEinmu}{\ensuremath{0.0020}}
\newcommand{\Npolbig}{\ensuremath{400}}
\newcommand{\Nbrbig}{\ensuremath{0.3}}

\newcommand{\NuTinv}{\ensuremath{0.03}}
\newcommand{\NgTinv}{\ensuremath{190}}

\newcommand{\NSPdiff}{\ensuremath{19.5609(51)}}
\newcommand{\NbandAlo}{182.55460}
\newcommand{\NbandAhi}{182.63620}
\newcommand{\NbandBlo}{22.80380}
\newcommand{\NbandBhi}{22.81400}

%% file: table_scaled.tex
% generated by calc/make_numbers.py
\textit{reduced-mass scaling} & & \\
\quad this work & \NEoneS & \NEtwoS\\
\quad Antognini \textit{et al.} 2022~\cite{Antognini:2022xoo} & \NOrev & \NTrev\\
\quad Tomalak 2019~\cite{Tomalak:2018uhr} & \NOTom & \NTTom\\
\midrule
\textit{lepton-mass scaling} & & \\
\quad Maro\'n \textit{et al.} 2026~\cite{Maron:2026wrm} & \NOMar & \\
\quad Peset and Pineda 2017~\cite{Peset:2016wjq} & \NOPP & \NTPP

%% file: table_budget.tex
% generated by calc/make_numbers.py
anomalous magnetic moment of the lepton & $1159.652$ & $1165.9$ & $1165.9$ \\
eVP in the one-photon exchange &  & $6147.5$ & $5440.3$ \\
relativistic and radiative, $\alpha^2$ & $-16.340$ & $-16.3$ & $16.9$ \\
radiative, $\alpha^3$ and higher & $-7.220$ & $-7.4$ & $-6.3$ \\
recoil in the two-photon exchange & $5.346$ & $869.9$ & $869.3$ \\
muon vacuum polarization, finite size & $0.071$ & $-26.3$ & $-26.3$ \\
recoil and finite size, $(Z\alpha)^2$ and $(Z\alpha)^3$ & $0.546$ & $40.9$ & $28.0$ \\
hadronic vacuum polarization & $0.061$ & $11.8$ & $11.8$ \\
weak interaction & $0.058$ & $12.0$ & $12.0$ \\
\midrule
sum & $1142.173$ & $8198.1$ & $7511.6$ \\
Zemach term and polarizability & $-38.694$ & $-7230.1$ & $-7224.6$ \\
$\tD_{\rm pol}$ & & $15.4$ & $15.4$ \\
neutral-pion exchange & & $-4.9$ & $-4.9$ \\
inelastic three-photon exchange & & $2.9$ & $2.9$ \\
\midrule
$\Delta$ & $1103.480$ & $981.4$ & $300.4$

%% file: table_changes.tex
% generated by calc/make_numbers.py
recoil and finite size, relative orders $(Z\alpha)^2$ and $(Z\alpha)^3$ & $-12.8$ & $-0.9$\\
non-scaling part of the polarizability, $\tD_{\rm pol}$ & $+2.8$ & $+0.4$\\
neutral-pion exchange & $-0.9$ & $-0.1$\\
inelastic three-photon exchange & $+0.5$ & $+0.1$\\
\midrule
recoil in the two-photon exchange & $+0.9$ & $+0.1$\\
hadronic vacuum polarization & $-1.6$ & $-0.4$\\
radiative corrections to the two-photon exchange & $-1.9$ & $-0.2$\\
other changes and rounding & $-0.6$ & $-0.1$\\
\midrule
sum & $-13.6$ & $-1.1$